\documentclass[aps,pra,reprint,floatfix,superscriptaddress,amsmath,amssymb]{revtex4-2}
\usepackage{mathtools,braket,graphicx}
\usepackage{tikz}
\usetikzlibrary{arrows.meta}
\usepackage[colorlinks=true,linkcolor=blue,citecolor=blue,urlcolor=blue]{hyperref}
\newcommand{\norm}[1]{\left\lVert #1\right\rVert}
\newcommand{\dd}{\mathrm{d}}
\newcommand{\ii}{\mathrm{i}}
\newcommand{\Hp}{H_{\parallel}}
\newcommand{\Ho}{H_{\perp}}
\newcommand{\Up}{U_{\parallel}}
\newcommand{\errU}{\epsilon_U}
\newcommand{\pleak}{p_{\mathrm{leak}}}
\begin{document}
\title{Error and leakage bounds for constrained quantum dynamics}
\author{Xianjue Zhao}
\affiliation{International Center for Quantum Materials, School of Physics, Peking University, Beijing 100871, China}
\author{Peiyun Ge}
\affiliation{State Key Laboratory of Low Dimensional Quantum Physics, Department of Physics, Tsinghua University, Beijing 100084, China}
\author{Li You}
\affiliation{State Key Laboratory of Low Dimensional Quantum Physics, Department of Physics, Tsinghua University, Beijing 100084, China}
\affiliation{Frontier Science Center for Quantum Information, Tsinghua University, Beijing 100084, China}
\affiliation{Beijing Academy of Quantum Information Sciences, Beijing 100193, China}
\affiliation{Hefei National Laboratory, Hefei 230088, China}
\author{Biao Wu}
\email{wubiao@pku.edu.cn}
\affiliation{International Center for Quantum Materials, School of Physics, Peking University, Beijing 100871, China}
\affiliation{Hefei National Laboratory, Hefei 230088, China}
\affiliation{Wilczek Quantum Center, Shanghai Institute for Advanced Studies,
Shanghai 201315, China}

\date{\today}

\begin{abstract}
A large energy gap can confine quantum dynamics to a subspace
with projector $P$.
For a gapped Hamiltonian $H_0$ subject to a time-dependent
perturbation $V(t)$, we establish rigorous upper bounds on
two dynamical errors. One is the leakage probability $\pleak(t)$,
describing the probability of finding the system outside
the subspace at time $t$. The other is the propagator error
$\errU(t)$, describing the deviation between the actual dynamics
generated by $H(t)=H_0+V(t)$ and the constrained approximation
generated by $PH(t)P$.
We show that our bounds directly imply the bounds of Marvian and Lidar
[Phys. Rev. Lett. \textbf{115}, 210402 (2015)] and
Gong \textit{et al.} [Phys. Rev. Lett. \textbf{124}, 210606 (2020)]
,and can be substantially tighter than these known bounds.
In a three-level Raman $\Lambda$ system, we demonstrate that
our bounds are asymptotically tight in both scaling and leading
coefficients, whereas the earlier bounds either fail to
reproduce the scaling or overestimate the leading coefficients.
We further consider the time-dependent many-body dynamics
of Rydberg atom arrays encoding the maximum independent-set
problem.
For given single-atom controls and evolution time, we show
that an energy gap linear in the number of atoms $n$ suffices
to make both the leakage probability $\pleak(t)$ and the
propagator error $\errU(t)$ arbitrarily small, whereas both the earlier bounds yield quadratic gap estimates
for the same accuracy.
Our results establish a general tighter link between
the energy cost of enforcing a constraint and the accuracy
of the resulting quantum dynamics.
\end{abstract}

\maketitle
\section{Introduction}
\label{sec:bounds}

The separation of energy scales plays a fundamental role in
simplifying the description of quantum systems.
An early example is the Born--Oppenheimer approximation,
introduced in 1927 to separate the fast electronic motion
from the slow nuclear motion in molecules%
~\cite{BornOppenheimer1927,SpohnTeufel2001}.
When a group of energy levels is well separated from the
remaining spectrum, it is often sufficient to consider only
the degrees of freedom within the corresponding Hilbert subspace.
This idea underlies a variety of approximations in quantum physics,
ranging from the elimination of far-detuned atomic levels in
quantum optics~\cite{Brion2007,James2007} to the effective description
of strongly correlated electrons in condensed matter
physics~\cite{Anderson1959,MacDonald1988}.
The simplest approximation of this kind consists of projecting
the full Hamiltonian $H$ onto an energetically isolated subspace
with projector $P$, resulting in a reduced Hamiltonian $PHP$.

The separation of energy scales is useful not only for simplifying
the description of quantum systems but also for engineering their
dynamics. By assigning a large energy penalty to states that violate
certain constraints, one can effectively restrict the evolution
of a quantum system to a desired Hilbert subspace.
In the limit of an infinite energy penalty, this mechanism
gives rise to quantum Zeno dynamics~\cite{Facchi2002,Facchi2008,Strong2019}.
It has been exploited to protect encoded quantum information
against errors~\cite{Jordan2006,Bookatz2015,Milad2017}
and to enforce gauge constraints in quantum
simulations~\cite{Gauge2020,Gauge2021}.
A particularly prominent example is the Rydberg blockade,
where strong interactions between nearby atoms suppress their
simultaneous excitation~\cite{Lukin2001,Urban2009,Gaetan2009,Saffman2010}.
The resulting constrained dynamics has attracted considerable
interest in the study of quantum many-body
scars~\cite{Fendley2004,Lesanovsky2012,Bernien2017,Turner2018,Ho2019}
and quantum optimization of the maximum independent-set
problem~\cite{Pichler2018,Lukin2022,nsr,Kim2022,
liujinguounitdisk,Andrist2023}.

An important question in these applications is how large
the energy gap must be and what conditions the time-dependent
perturbation must satisfy for the constrained approximation
to be accurate.
For a given Hamiltonian $H(t)$, how far can the actual
evolution deviate from that generated by $PH(t)P$?
Marvian and Lidar~\cite{Marvian2015} and Gong
\textit{et al.}~\cite{GongPRL,GongPRA} addressed these
questions in two important studies. Their global bounds
estimate the coupling between the two subspaces by the
norm of the full perturbation, leaving considerable room
for improvement.

Here we consider a finite-dimensional quantum system with a gapped
Hamiltonian $H_0$. Let $P$ project onto an isolated energy band
and $Q=I-P$. The energy gap $\Delta_0$ is the minimum distance
between the interval spanned by this band and the remaining
spectrum, which may lie on either or both sides.
Setting $\hbar=1$, we take
\begin{equation}
 H(t)=H_0+V(t),\qquad \Delta_0>2\norm{V(t)},
 \label{eq:H}
\end{equation}
where $V(t)$ is absolutely continuous, $\norm{\cdot}$ denotes
the operator norm, and the inequality holds throughout the
evolution.
We write $H(t)=\Hp(t)+\Ho(t)$, where $\Hp=PHP+QHQ$
governs the evolution within each subspace and
$\Ho=PVQ+QVP$ couples them.

Let $U(t)$ and $\Up(t)$ be the propagators generated by $H(t)$
and $\Hp(t)$, respectively, with $U(0)=\Up(0)=I$.
Within $P$, $\Up(t)$ is generated by $PH(t)P$.
We define the propagator error and the leakage probability by
\begin{equation}
 \errU(t)=\norm{(U-\Up)P},\qquad
 \pleak(t)=\norm{QUP}^2.
 \label{eq:error}
\end{equation}
These operator norms account for all initial states in $P$.
The propagator error includes any overall phase difference.
Since $Q\Up(t)P=0$, $\sqrt{\pleak(t)}\leq\errU(t)$.

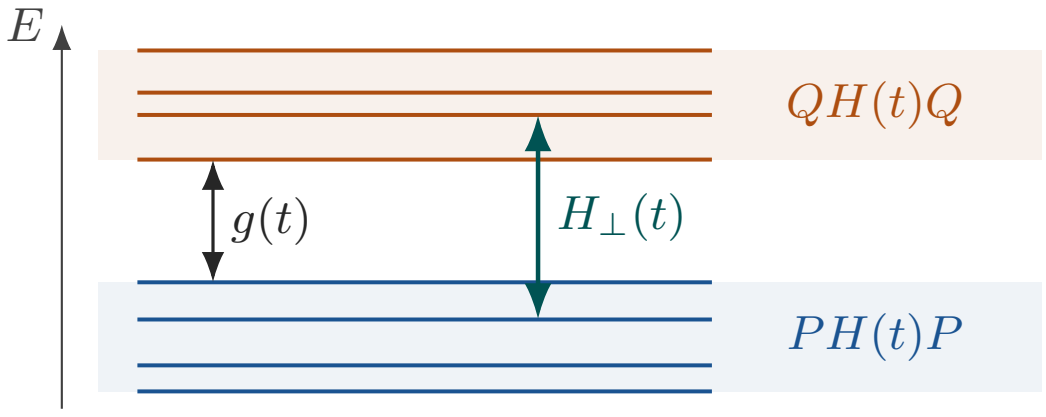
\begin{figure}[t]
\centering
\begin{tikzpicture}[x=1cm,y=.82cm,>=Latex,font=\small]
\definecolor{low}{RGB}{26,83,145}
\definecolor{high}{RGB}{173,78,16}
\draw[->,black!75] (0,0)--(0,3.10) node[left] {$E$};
\fill[low!7] (.24,.14) rectangle (6.48,1.02);
\fill[high!8] (.24,2.01) rectangle (6.48,2.89);
\foreach \y in {.14,.35,.72,1.02} {\draw[low,line width=.75pt] (.50,\y)--(4.30,\y);}
\foreach \y in {2.01,2.37,2.55,2.89} {\draw[high,line width=.75pt] (.50,\y)--(4.30,\y);}
\node[low] at (5.38,.58) {$P H(t) P$};
\node[high] at (5.38,2.45) {$Q H(t) Q$};
\draw[<->,black!85,semithick] (1,1.02)--node[right]{$g(t)$}(1,2.01);
\draw[<->,line width=.85pt,teal!65!black] (3.15,.72)--node[right]{$\Ho(t)$}(3.15,2.37);
\end{tikzpicture}
\caption{Spectra of the two blocks of $\Hp(t)$. The coupling $\Ho(t)$ connects bands separated by $g(t)$.}
\label{fig:scheme}
\end{figure}

Let $g(t)$ denote the distance between the spectra of
$PH(t)P$ and $QH(t)Q$ on their respective subspaces
[Fig.~\ref{fig:scheme}]. Each eigenvalue of either block
shifts by at most $\norm{V(t)}$ from its unperturbed value,
so that
\begin{equation}
 g(t)\geq\Delta_0-2\norm{V(t)}>0.
 \label{eq:gap}
\end{equation}

Our bounds depend on how strongly the perturbation mixes
the two subspaces and how rapidly the perturbed subspace
changes in time. We denote the respective upper bounds
by $\chi(t)$ and $\Gamma(t)$ and obtain
\begin{align}
 \errU(t)&\leq\chi(0)+\chi(t)\nonumber\\
 &\quad+\int_0^t\!\bigl[\Gamma(u)+\chi(u)\norm{\Ho(u)}\bigr]\,\dd u,
 \label{eq:errorbound}\\
 \sqrt{\pleak(t)}&\leq\chi(0)+\chi(t)+\int_0^t\!\Gamma(u)\,\dd u,
 \label{eq:leakbound}
\end{align}
where
\begin{align}
 \chi(t)&=\min\left\{\frac{\norm{\Ho(t)}}{g(t)},
                \frac{\norm{V(t)}}{\Delta_0-\norm{V(t)}}\right\},
 \label{eq:mixing}\\
 \Gamma(t)&=\frac{\min\bigl\{\norm{\dot\Ho(t)}+2\chi(t)\norm{\dot\Hp(t)},
                       \norm{\dot V(t)}\bigr\}}{\Delta_0-2\norm{V(t)}}.
 \label{eq:rate}
\end{align}
One may replace $g(t)$ by its lower bound in Eq.~\eqref{eq:gap}.
The proof is given in Appendix~\ref{app:proof}.

In our notation, the bounds of Marvian and
Lidar~\cite{Marvian2015} for differentiable $V(t)$ read
\begin{align}
 \sqrt{\pleak(t)}
 &\leq\frac{2[\norm{V(0)}+\norm{V(t)}]}{\Delta_0}
 \nonumber\\
 &\quad+2\int_0^t\!\frac{\norm{\dot V(u)}}{\Delta_0-2\norm{V(u)}}\,\dd u,
 \label{eq:priorMLp}\\
 \errU(t)
 &\leq\frac{4\norm{V(0)}}{\Delta_0}
 +4\int_0^t\!\frac{\norm{\dot V(u)}}{\Delta_0-2\norm{V(u)}}\,\dd u
 \nonumber\\
 &\quad+\frac{4}{\Delta_0}\int_0^t\!
 \norm{V(u)}\bigl[\norm{V(u)}+\delta E\bigr]\,\dd u,
 \label{eq:priorMLu}
\end{align}
where $\delta E$ is the width of the unperturbed band
[Supplemental Material of Ref.~\cite{Marvian2015}, Eqs.~(A1) and (A2)].

For $V(t)=V$, Gong \textit{et al.}~\cite{GongPRL,GongPRA}
bounded the error in an observable $O$ with $\norm O=1$.
For $\norm V\ll\Delta_0$ and $\norm Vt=O(1)$, they found
\begin{align}
 \epsilon_O(t)&\equiv\norm{P(U^\dagger OU-\Up^\dagger O\Up)P}
 \nonumber\\
 &\leq\frac{4\norm V+2\norm V^2t}{\Delta_0}
 +O\!\left(\frac{\norm V^2}{\Delta_0^2}\right).
 \label{eq:priorGong}
\end{align}

We first show how Eqs.~\eqref{eq:errorbound} and~\eqref{eq:leakbound}
recover Eqs.~\eqref{eq:priorMLp}--\eqref{eq:priorGong}.
The exact dynamics of a three-level Raman $\Lambda$ system
then shows that our static bounds are asymptotically tight
in both scaling and leading coefficients. Finally, we show
that a gap linear in the atom number suffices for
independent-set dynamics in Rydberg arrays at fixed
single-atom controls and duration.

\section{Relation to previous bounds}
\label{sec:static}

To recover Eqs.~\eqref{eq:priorMLp}--\eqref{eq:priorGong},
it suffices to use the coarse estimates
$\norm{\Ho}\leq\norm V$ and
\begin{equation}
 \chi\leq\frac{\norm V}{\Delta_0-\norm V}
 \leq\frac{2\norm V}{\Delta_0},\qquad
 \Gamma\leq\frac{\norm{\dot V}}{\Delta_0-2\norm V}.
 \label{eq:fullnorm}
\end{equation}

\begin{figure*}[t]
\centering
\begin{tikzpicture}[x=1cm,y=1cm,font=\small,>=Latex,
  exact/.style={draw=black!88,line width=.91pt},
  ours/.style={draw=bluecurve,line width=1.05pt,dash pattern=on 4.2pt off 1.8pt},
  ml/.style={draw=ochre,line width=1pt,dash pattern=on 4pt off 1.5pt on 1pt off 1.5pt},
  gong/.style={draw=greenCurve,line width=1.1pt,dotted,line cap=round}]
\definecolor{bluecurve}{RGB}{26,83,165}
\definecolor{ochre}{RGB}{186,78,15}
\definecolor{greenCurve}{RGB}{0,122,98}
\node[font=\bfseries\small] at (.03,3.54) {(a)};
\draw[bluecurve,line width=1.05pt] (.25,.35)--(1.47,.35) (2.65,.35)--(3.87,.35);
\node[bluecurve,below] at (.87,.31) {$\ket0$};
\node[bluecurve,below] at (3.26,.31) {$\ket1$};
\draw[ochre,line width=1.05pt] (1.45,3.05)--(2.67,3.05);
\node[ochre,above] at (2.06,3.08) {$\ket e$};
\draw[black!50,densely dotted] (.25,3.05)--(1.45,3.05);
\draw[<->,black!75] (.27,.39)--node[left]{$g$}(.27,3.01);
\draw[<->,semithick,black!75] (1.03,.44)--node[pos=.44,left=-.5pt]{$v/\sqrt2$}(1.85,2.96);
\draw[<->,semithick,black!75] (2.27,2.96)--node[pos=.56,right=-.5pt]{$v/\sqrt2$}(3.09,.44);
\begin{scope}[shift={(5.12,0)}]
\node[font=\bfseries\small] at (-.73,3.54) {(b)};
\node[anchor=west] at (-.15,3.54) {$\pleak(t)$};
\node[anchor=east] at (5.18,3.54) {$g/v=10$};
\begin{scope}[x=1.275cm,y=7.5cm]
\foreach \y/\tick in {0/0,.04/0.04,.16/0.16,.28/0.28,.4/0.40}{
 \draw[black!13] (0,\y)--(4,\y);
 \draw[black!70] (-.053,\y)--(0,\y) node[left=1.5pt,font=\scriptsize] {$\tick$};}
\foreach \x in {0,1,2,3,4}{
 \draw[black!70] (\x,0)--(\x,-.009) node[below=1.5pt,font=\scriptsize] {$\x$};}
\draw[black!80] (0,.42)--(0,0)--(4,0);
\draw[gong] plot[domain=0:4,samples=161,variable=\x]
 ({\x},{((2+\x)/10)^2});
\draw[ml] (0,.16)--(4,.16);
\draw[ours] (0,.04)--(4,.04);
\draw[exact] plot[domain=0:4,samples=600,variable=\x]
 ({\x},{sin(deg(sqrt(26)*\x))^2/26});
\node at (2,-.0746) {$vt$};
\end{scope}
\end{scope}
\begin{scope}[shift={(11.52,0)}]
\node[font=\bfseries\small] at (-.72,3.54) {(c)};
\node[anchor=west] at (-.15,3.54) {$\errU(t)$};
\node[anchor=east] at (5.18,3.54) {$g/v=32$};
\begin{scope}[x=.425cm,y=1.85294cm]
\foreach \y/\tick in {0/0,.4/0.4,.8/0.8,1.2/1.2,1.6/1.6}{
 \draw[black!13] (0,\y)--(12,\y);
 \draw[black!70] (-.16,\y)--(0,\y) node[left=1.5pt,font=\scriptsize] {$\tick$};}
\foreach \x in {0,3,6,9,12}{
 \draw[black!70] (\x,0)--(\x,-.036) node[below=1.5pt,font=\scriptsize] {$\x$};}
\draw[black!80] (0,1.7)--(0,0)--(12,0);
\draw[ml] (0,.125)--(12,1.625);
\draw[gong] (0,.125)--(12,.875);
\draw[ours] (0,.0625)--(12,.4375);
\pgfmathsetmacro{\de}{2/(32+sqrt(1028))}
\draw[exact,line join=round] plot[domain=0:12,samples=1351,variable=\x]
 ({\x},{2*sqrt(((32+\de)*sin(deg(\de*\x/2))^2+
 \de*sin(deg((32+\de)*\x/2))^2)/sqrt(1028))});
\node at (6,-.302) {$vt$};
\end{scope}
\end{scope}
\foreach \x/\style/\txt in {1.19/exact/{Exact},4.06/ours/{This work},7.65/ml/{Marvian and Lidar},12.58/gong/{Gong \textit{et al.}}}{
 \draw[\style] (\x,-1.11)--++(.82,0) node[anchor=west,text=black,inner xsep=4pt]{\txt};}
\end{tikzpicture}
\caption{Exact dynamics and upper bounds in a Raman $\Lambda$ system.
(a) Both transitions have coupling strength $v/\sqrt2$ and detuning $g$.
(b) Each leakage peak reaches $1/26$, close to $\pleak^{\rm TW}=1/25$.
(c) The propagator error approaches $\errU^{\rm TW}(t)$ for $1/v\ll t\ll g/v^2$.
The dotted curves follow from the leading terms in Eq.~\eqref{eq:priorGong}.}
\label{fig:transfer}
\end{figure*}
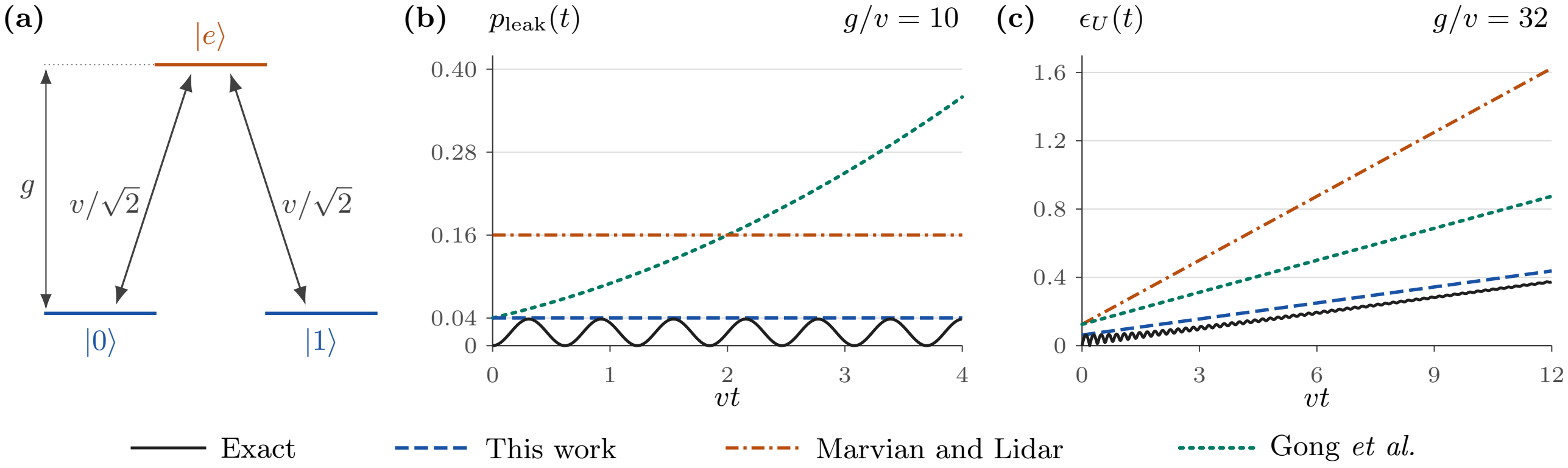

\subsection{Bounds of Marvian and Lidar}

Substituting Eq.~\eqref{eq:fullnorm} into Eq.~\eqref{eq:leakbound}
immediately gives Eq.~\eqref{eq:priorMLp} with the prefactor
of the integral reduced from $2$ to $1$.

To recover Eq.~\eqref{eq:priorMLu}, we also bound $\chi(t)$
in terms of the initial perturbation. Almost everywhere,
\[
 \left|\frac{\dd}{\dd t}
 \frac{\norm V}{\Delta_0-\norm V}\right|
 \leq\frac{\Delta_0\norm{\dot V}}{(\Delta_0-\norm V)^2}
 \leq\frac{\norm{\dot V}}{\Delta_0-2\norm V}.
\]
Integrating from $0$ to $t$ bounds the endpoint term
$\chi(t)$ in Eq.~\eqref{eq:errorbound}. Using
Eq.~\eqref{eq:fullnorm} for the remaining terms gives
\begin{align}
 \errU(t)&\leq\frac{4\norm{V(0)}}{\Delta_0}
 +2\int_0^t\!\frac{\norm{\dot V(u)}}{\Delta_0-2\norm{V(u)}}\,\dd u
 \nonumber\\
 &\quad+\frac{2}{\Delta_0}\int_0^t\!\norm{V(u)}^2\,\dd u.
 \label{eq:MLprop}
\end{align}
This halves both integral prefactors in Eq.~\eqref{eq:priorMLu}
and removes the dependence on $\delta E$.

\subsection{Observable bound of Gong et al.}

For $V(t)=V$, we have $\Gamma=0$. Using $\chi\leq\norm{\Ho}/g$
in Eqs.~\eqref{eq:errorbound} and~\eqref{eq:leakbound} gives
\begin{equation}
 \begin{aligned}
 \errU(t)&\leq\frac{2\norm{\Ho}}{g}
              +\frac{\norm{\Ho}^2}{g}t,\\
 \sqrt{\pleak(t)}&\leq\frac{2\norm{\Ho}}{g}.
 \end{aligned}
 \label{eq:staticU}
\end{equation}
For $\norm O=1$, the triangle inequality and
Eqs.~\eqref{eq:errorbound} and~\eqref{eq:fullnorm} give
\begin{equation}
 \epsilon_O(t)\leq 2\errU(t)
 \leq\frac{4\norm V+2\norm V^2t}{\Delta_0-\norm V}.
 \label{eq:obs}
\end{equation}
Expanding Eq.~\eqref{eq:obs} at fixed $\norm Vt$ recovers
the large-gap bound of Gong \textit{et al.}~\cite{GongPRL}
in Eq.~\eqref{eq:priorGong}. The step $\norm{\Ho}\leq\norm V$
can change the scaling with system size, as we show in
Sec.~\ref{sec:graph}.

\section{Tightness of the bounds in a Raman
\texorpdfstring{$\Lambda$}{Lambda} system}
\label{sec:toy}

In a three-level Raman $\Lambda$ system, we show that our
static bounds are optimal in both scaling and leading
coefficients. The superscripts $\mathrm{TW}$, $\mathrm{ML}$,
and $\mathrm{G}$ denote our bounds, those of Marvian and
Lidar~\cite{Marvian2015}, and the estimates we derive from
the observable bound of Gong \textit{et al.}~\cite{GongPRL,GongPRA},
respectively.

\subsection{Exact solution}

Consider the Raman $\Lambda$ system at two-photon
resonance~\cite{Brion2007,Raman2024} shown in
Fig.~\ref{fig:transfer}(a). In the rotating frame the
two lower states $\ket0$ and $\ket1$ have zero energy
and each couples to $\ket e$ with amplitude $v/\sqrt2$.
The common one-photon detuning is $g$.
Introducing the bright and dark states
$\ket{\pm}=(\ket0\pm\ket1)/\sqrt2$ amounts to the
Morris--Shore transformation~\cite{MorrisShore1983}.
The time-independent Hamiltonian reads
\begin{equation}
 H=g\ket e\bra e+v(\ket e\bra+ +\ket+\bra e).
 \label{eq:three}
\end{equation}
Here $P=\ket0\bra0+\ket1\bra1$, $\Delta_0=g$ and
$\norm{V}=\norm{\Ho}=v$. We take $g>2v>0$.
Thus $\chi=v/g$ and $\Gamma=0$.

Since $PHP=0$, the constrained evolution leaves every
state in $P$ unchanged. Diagonalizing $H$, we find that
$\ket-$ has zero energy and the other two eigenvalues
are $-\delta$ and $g+\delta$, where
$\delta=(\sqrt{g^2+4v^2}-g)/2$. The survival amplitude of
the bright state is
\begin{equation}
 a(t)=\bra+U(t)\ket+
 =\frac{(g+\delta)e^{\ii\delta t}+\delta e^{-\ii(g+\delta)t}}
 {g+2\delta}.
 \label{eq:bright}
\end{equation}
Only the bright component contributes to either error.
Unitarity then gives
\begin{equation}
 \pleak(t)=1-|a(t)|^2,\qquad
 \errU^2(t)=2-2\operatorname{Re}a(t).
 \label{eq:exactcurves}
\end{equation}

\subsection{Leakage probability}

Equations~\eqref{eq:bright} and~\eqref{eq:exactcurves} yield
the exact analytical expression for the leakage probability,
\begin{equation}
 \pleak(t)=\frac{4v^2}{g^2+4v^2}
 \sin^2\!\left(\frac{g+2\delta}{2}t\right).
 \label{eq:exactpeak}
\end{equation}
Equations~\eqref{eq:staticU} and~\eqref{eq:priorMLp} give the
time-independent bounds of this work and of Marvian and
Lidar, respectively.
To apply Eq.~\eqref{eq:priorGong} at a given $t$, choose
$O=2R-I$, where $R$ projects onto the positive eigenspace
of $U\ket+\bra+U^\dagger-\ket+\bra+$.
Then $2\sqrt{\pleak(t)}\leq\epsilon_O(t)\leq\epsilon_O^{\rm G}(t)$.
We use the leading expression $\epsilon_O^{\rm G}(t)=(4v+2v^2t)/g$
from Eq.~\eqref{eq:priorGong}. In this model,
Eq.~\eqref{eq:staticU} and $\epsilon_O\leq2\errU$ ensure
its validity for all $t$.
The three bounds in Fig.~\ref{fig:transfer}(b) are
\begin{equation}
 \pleak^{\rm TW}=\frac{4v^2}{g^2},\;
 \pleak^{\rm ML}=\frac{16v^2}{g^2},\;
 \pleak^{\rm G}(t)=\frac{(2v+v^2t)^2}{g^2}.
 \label{eq:ramanP}
\end{equation}

The leakage peaks at $t_k=(2k+1)\pi/(g+2\delta)$ all
have the same height $4v^2/(g^2+4v^2)$.
At fixed $v>0$, we take $g/v\to\infty$ along a sequence
of peaks with $t_k\to\infty$. Then
\begin{equation}
 \frac{\pleak}{\pleak^{\rm TW}}\to1,\qquad
 \frac{\pleak}{\pleak^{\rm ML}}\to\frac14,\qquad
 \frac{\pleak}{\pleak^{\rm G}}\to0.
 \label{eq:peakratios}
\end{equation}

\subsection{Propagator error}

For the input $\ket0$, we have $2\bra0 U(t)\ket0=1+a(t)$.
Using $\ket0$ in place of $\ket+$ in $R$ therefore gives
$\errU(t)\leq 2\sqrt{1-|\bra0 U(t)\ket0|^2}\leq\epsilon_O^{\rm G}(t)$.
Together with Eqs.~\eqref{eq:staticU} and~\eqref{eq:priorMLu},
this yields the bounds in Fig.~\ref{fig:transfer}(c),
\begin{equation}
 \begin{aligned}
 \errU^{\rm TW}(t)&=\frac{2v}{g}+\frac{v^2t}{g},\\
 \errU^{\rm ML}(t)&=\frac{4v}{g}+\frac{4v^2t}{g},\\
 \errU^{\rm G}(t)&=\frac{4v}{g}+\frac{2v^2t}{g}.
 \end{aligned}
 \label{eq:ramanU}
\end{equation}

At the leakage peaks, Eq.~\eqref{eq:bright} reduces to
$a(t_k)=g e^{\ii\delta t_k}/(g+2\delta)$.
Hence $\errU(t_k)\sim 2v/g$ for $vt_k\ll1$ and
$\errU(t_k)\sim v^2t_k/g$ for $1\ll vt_k\ll g/v$.
In the latter regime, as $v/g\to0$,
\begin{equation}
 \frac{\errU}{\errU^{\rm TW}}\to1,\qquad
 \frac{\errU}{\errU^{\rm ML}}\to\frac14,\qquad
 \frac{\errU}{\errU^{\rm G}}\to\frac12.
 \label{eq:slopetight}
\end{equation}
Of the three sets of bounds, only ours reproduce both the
scaling and the leading coefficients of $\pleak$ and $\errU$.
Equations~\eqref{eq:peakratios} and~\eqref{eq:slopetight}
show that both bounds are asymptotically tight, with the
ratios of the exact values to our bounds tending to unity
at the same leakage peaks.

\section{Blockade strength for independent-set dynamics}
\label{sec:graph}

In the Raman $\Lambda$ system, the entire perturbation
couples $P$ to $Q$, so $\norm{\Ho}=\norm V$. We now
consider a time-dependent many-body Hamiltonian for which
the two norms scale differently with system size.
Our example is the maximum independent-set (MIS) problem
encoded in Rydberg atom arrays%
~\cite{Pichler2018,Lukin2022,wupra,yucpl,nsr}.
Given a simple graph with $n$ vertices and edge set $\mathcal A$,
an independent set (IS) is a subset of vertices no two of
which are connected by an edge. The MIS problem aims to find
an IS of the largest possible size.

By associating each vertex with a two-level atom and each
edge with a repulsive interaction between Rydberg excitations,
one can encode the MIS problem in the Hamiltonian
\begin{equation}
 H(t)=\omega_0\!\sum_{(i,j)\in\mathcal A}n_i n_j
 +\frac{\Omega(t)}{2}\sum_i\sigma_i^x
 -\frac{\Delta(t)}{2}\sum_i\sigma_i^z,
 \label{eq:rydberg}
\end{equation}
where $n_i=(I+\sigma_i^z)/2$ is the Rydberg excitation
number operator, $\omega_0>0$ is the blockade strength,
$\Omega(t)$ is the Rabi frequency, and $\Delta(t)$ is the
detuning. Here we assume a uniform interaction strength
on all edges and neglect interactions between atoms
corresponding to nonadjacent vertices.

The first term in Eq.~\eqref{eq:rydberg} is $H_0$, and the
remaining two terms constitute the drive $V(t)$.
The ground space of $H_0$ is spanned by configurations
corresponding to ISs and has projector $P=\prod_{(i,j)\in\mathcal A}(I-n_i n_j)$.
Exciting just the two endpoints of an edge costs $\omega_0$.
Thus $\Delta_0=\omega_0$ for every graph with at least one
edge. For an edgeless graph $P=I$ and both errors vanish.

For $\Omega=0$ and $0<\Delta<\omega_0$, removing an
excitation from any violated edge lowers the energy.
Within the IS subspace each excitation lowers the energy
by $\Delta$. The ground states therefore correspond
precisely to the MISs.
A nonzero $\Omega(t)$ induces transitions between different
configurations, allowing the system to explore the IS
subspace in the strong-blockade regime
$\omega_0\gg|\Omega(t)|,|\Delta(t)|$.
The time dependence of $\Delta(t)$ and $\Omega(t)$ can be
optimized to enhance the probability of finding an MIS
at the end of the evolution~\cite{Pichler2018,Lukin2022,nsr}.

How large a gap suffices as the array grows? We keep the
evolution time $T$ and the absolutely continuous single-atom
controls $\Delta(t)$ and $\Omega(t)$ on $[0,T]$ unchanged
as $n$ increases. For any $0<\eta<1$, choosing $\omega_0=cn$
with $c$ sufficiently large ensures
\begin{equation}
 \max_{0\leq t\leq T}\pleak(t)\leq\eta,\qquad
 \max_{0\leq t\leq T}\errU(t)\leq\eta.
 \label{eq:target}
\end{equation}
The constant $c$ can be chosen uniformly over all graphs
and all initial states in the IS subspace.

The key distinction is between the strength of the full
drive and its coupling out of the IS subspace. We have
\begin{align}
 \norm{V(t)}&=\frac{n}{2}\sqrt{\Omega^2(t)+\Delta^2(t)},
 \label{eq:full}\\
 \norm{\Ho(t)}&\leq\sqrt{\frac{n}{2}}\,|\Omega(t)|.
 \label{eq:rydbergcoupling}
\end{align}
Equation~\eqref{eq:full} follows because the single-atom
drives commute across sites.

To establish Eq.~\eqref{eq:rydbergcoupling}, we use the
structure of the IS constraint.
Since the detuning term commutes with $P$, only the Rabi
drive contributes to $\Ho(t)$.
Consider the matrix $M=Q\sum_i\sigma_i^x P$ in the
configuration basis.
Starting from an IS, a single spin flip can generate
at most $n$ configurations violating the IS constraint.
Conversely, starting from a configuration violating the
constraint, there are at most two ways to restore an IS
by a single spin flip, since one must remove one of the
two excitations on any given violated edge.
Each column of $M$ thus contains at most $n$ ones and each
row at most two, giving
$\norm{M}^2\leq\norm{M}_1\norm{M}_\infty\leq 2n$.
Equation~\eqref{eq:rydbergcoupling} follows from
$\norm{\Ho}=\norm{QVP}=|\Omega|\norm{M}/2$.

The propagator bound in Eq.~\eqref{eq:priorMLu} involves the square of
the full drive strength through the term
\[
 \frac{4}{\omega_0}\int_0^T\!\dd u\,\norm{V(u)}^2
 =\frac{n^2}{\omega_0}\int_0^T\!\dd u\,(\Omega^2+\Delta^2).
\]
For a nonzero drive, the integral is positive and independent
of $n$. Controlling this term alone therefore gives a
quadratic estimate for $\omega_0$. For a static drive, the
finite-gap observable bound of Gong \textit{et al.}
[Eq.~(7) of Ref.~\cite{GongPRA}] likewise contains a term
asymptotic to $2\norm V^2T/\omega_0$ for $\norm V\ll\omega_0$.

In Eq.~\eqref{eq:errorbound}, the term that accumulates
even at constant drive is instead controlled by
$\norm{\Ho}^2/g$. Let
$A=\max_{0\leq t\leq T}\sqrt{\Omega^2(t)+\Delta^2(t)}$
be the peak single-atom drive strength. For $\omega_0=cn$
with $c>A$, Eqs.~\eqref{eq:gap} and~\eqref{eq:full} give
$g(t)\geq\omega_0-2\norm{V(t)}\geq n(c-A)$. It follows that
\[
 \chi(t)\norm{\Ho(t)}
 \leq\frac{\norm{\Ho(t)}^2}{g(t)}
 \leq\frac{\Omega^2(t)}{2(c-A)}.
\]
The factor of $n$ in $\norm{\Ho}^2$ cancels against
the gap. The endpoint terms and the integral of $\Gamma$
are all $O(n^{-1/2})$
(Appendix~\ref{app:pulse}). We thus obtain
\begin{align}
 \max_{0\leq t\leq T}\errU(t)
 &\leq\frac{\int_0^T\Omega^2(u)\,\dd u}{2(c-A)}
 +O(n^{-1/2}),
 \label{eq:scalederror}\\
 \max_{0\leq t\leq T}\pleak(t)
 &=O(n^{-1}).
 \label{eq:scaledleak}
\end{align}
An explicit choice of $c$ satisfying Eq.~\eqref{eq:target}
for all $n$ is given in Appendix~\ref{app:pulse}.

At a given accuracy, the bounds of Marvian and
Lidar~\cite{Marvian2015} give a linear blockade estimate
for $\pleak$ and a quadratic one for $\errU$
[Eqs.~\eqref{eq:priorMLp} and~\eqref{eq:priorMLu}].
For a static drive, the global bound of Gong
\textit{et al.}~\cite{GongPRL,GongPRA} also gives a quadratic
blockade estimate for a prescribed observable error.
Our bounds show that $\omega_0=cn$ suffices to make both
errors arbitrarily small throughout the driven evolution.
At fixed $c>A$, our leakage bound decays as $1/n$, whereas
the estimate from Eq.~\eqref{eq:priorMLp} is independent of $n$.

\section{Conclusion}

In this work, we have established universal bounds on the
leakage probability and the propagator error for
time-dependent constrained quantum dynamics.
We show that our results directly imply the bounds of
Marvian and Lidar~\cite{Marvian2015} and Gong
\textit{et al.}~\cite{GongPRL} and yield tighter estimates
in both applications considered here.
In the Raman $\Lambda$ system, our bounds are
asymptotically optimal in both scaling and leading
coefficients. The earlier estimates~\cite{Marvian2015,GongPRL,GongPRA} either fail to capture
the scaling or overestimate the leading coefficients.
For independent-set dynamics in Rydberg atom arrays,
we show that $\omega_0=cn$ suffices to make both
$\pleak$ and $\errU$ arbitrarily small for fixed
single-atom controls and evolution time. At the same
accuracy, the propagator bound of Marvian and Lidar
and the bound of Gong \textit{et al.}
both yield the estimate $\omega_0\propto n^2$.

Our bounds reveal that the structure of the interaction
between the constrained subspace and its complement
merits careful attention. Neglecting it can change even
the predicted scaling of the energy cost with system size.
Engineering the matrix elements of $QH(t)P$ while keeping
$PH(t)P$ fixed may allow us to improve the accuracy of
constrained dynamics at a given energy gap.

\begin{acknowledgments}
X.Z. thanks Hongye Yu and Zhigang Hu for helpful discussions.
X.Z. and B.W. acknowledge support from the National Natural
Science Foundation of China (NSFC) under Grants No.~92365202,
No.~12475011, and No.~11921005, the National Key R\&D Program
of China (2024YFA1409002), the Shanghai Municipal Science and Technology Project
(Grant No.~25LZ2601100), and the Shanghai Municipal Science and
Technology Major Project (Grant No.~2019SHZDZX01).
P.G. and L.Y. acknowledge support from the NSFC under Grants
No.~92565306 and No.~92265205 and from the Innovation Program
for Quantum Science and Technology (2021ZD0302100).
This work was supported by the High-performance Computing
Platform of Peking University.
\end{acknowledgments}
\appendix
\section{Derivation of the bounds}\label{app:proof}
Let $\Pi(t)$ be the instantaneous spectral projector of
$H(t)$ onto the band originating from $P$. More precisely,
if $k$ levels of $H_0$ lie below the band and $p$ is the
rank of $P$, then $\Pi(t)$ selects levels $k+1$ through
$k+p$ in increasing order, counting multiplicities.
By Weyl's inequalities~\cite{HornJohnson}, each eigenvalue
shifts by at most $\norm{V(t)}$. The gap to the remaining
spectrum is therefore at least $\Delta_0-2\norm{V(t)}>0$.
Applying the same argument to the two diagonal blocks
gives Eq.~\eqref{eq:gap}.
On each compact time interval the gap is bounded away from
zero. The spectral projector $\Pi$ is thus absolutely
continuous, as follows locally from the contour integral
of the resolvent. All derivatives below hold almost
everywhere. Write
$d(t)=\norm{\Pi(t)-P}$ and define
\[
 \mathcal L(t)=d(0)+d(t)+\int_0^t\norm{\dot\Pi(u)}\,\dd u .
\]

For leakage we follow the spectral-projection argument of
Marvian and Lidar~\cite{Marvian2015}. Differentiating the
projector in the Heisenberg picture gives
\[
 \partial_t(U^\dagger\Pi U)=U^\dagger\dot\Pi U.
\]
Thus $\norm{\Pi(t)U(t)-U(t)\Pi(0)}\leq
\int_0^t\norm{\dot\Pi}\,\dd u$.
Replacing both projectors by $P$ adds at most $d(t)+d(0)$ to the bound.
Since $\norm{QUP}\leq\norm{PU-UP}$, this gives
\begin{equation}
 \sqrt{\pleak(t)}\leq\mathcal L(t).
 \label{eq:projectorleak}
\end{equation}

To compare the propagators, insert the same projector
between the actual and constrained evolutions. We obtain
\begin{equation}
 \partial_t(U^\dagger\Pi\Up P)
 =U^\dagger(\dot\Pi+\ii\Pi\Ho)\Up P.
 \label{eq:intertwine}
\end{equation}
Since $\Up P=P\Up P$ and $\Ho P=Q\Ho P$,
\[
 \norm{\Pi\Ho\Up P}\leq\norm{\Pi Q}\norm{\Ho}
 \leq d\norm{\Ho}.
\]
At the endpoints we use $\norm{\Pi(0)P-P}\leq d(0)$ and
$\norm{(I-\Pi(t))\Up(t)P}\leq d(t)$. Integrating
Eq.~\eqref{eq:intertwine} and using
$\errU=\norm{U^\dagger\Up P-P}$ gives
\begin{equation}
 \errU(t)\leq\mathcal L(t)+\int_0^t d(u)\norm{\Ho(u)}\,\dd u .
 \label{eq:projectorprop}
\end{equation}

To bound $d$, we use a residual estimate~\cite{Davis1970,Bhatia1997}.
Let $A$ be Hermitian on $P$ and let $H_{\rm out}$ be the
restriction of $H$ to $I-\Pi$. Suppose the spectrum of
$H_{\rm out}$ lies outside the spectral interval of $A$,
at distance at least $s>0$. With $X=(I-\Pi)P$ regarded
as a map from $P$ to $I-\Pi$, we have
\[
 H_{\rm out}X-XA=(I-\Pi)(HP-PA).
\]
If $[E-h,E+h]$ is the spectral interval of $A$, the least
singular value of $H_{\rm out}-E$ is at least $h+s$,
whereas $\norm{A-E}=h$. Subtracting $E$ from both operators
and applying the reverse triangle inequality gives
$\norm{H_{\rm out}X-XA}\geq s\norm X$.
The projectors $P$ and $\Pi$ have equal rank, so
\begin{equation}
 d=\norm{(I-\Pi)P}\leq\frac{\norm{HP-PA}}{s}.
 \label{eq:residual}
\end{equation}

For $A=(PHP)|_P$, the residual is $QHP$.
By Eq.~\eqref{eq:H}, $(QHQ)|_Q$ still has $k$ levels below
the interval of $A$ and all its other levels above it.
Write $\lambda_j$ and $\mu_j$ for the ordered eigenvalues of
$H$ and $(QHQ)|_Q$, respectively. Cauchy interlacing~\cite{HornJohnson} gives
\[
 \lambda_k\leq\mu_k,\qquad
 \lambda_{k+p+1}\geq\mu_{k+1},
\]
omitting a side if it is empty. The outer levels of $H$
are therefore at least as far from the interval of $A$
as those of $(QHQ)|_Q$. Equation~\eqref{eq:residual} gives
$d\leq\norm{\Ho}/g$ even for a band in the middle of the spectrum.

Taking instead $A=(PH_0P)|_P$ in the same estimate gives
$HP-PA=VP$. The spectral interval of $A$ is fixed,
so only the shift of the outer levels enters the separation,
giving $s\geq\Delta_0-\norm V$. Combining the estimates yields
\begin{equation}
 d\leq\min\left\{\frac{\norm{\Ho}}{g},
 \frac{\norm V}{\Delta_0-\norm V}\right\}=\chi.
 \label{eq:displacement}
\end{equation}

To bound $\norm{\dot\Pi}$, we differentiate $[H,\Pi]=0$ to obtain
$[H,\dot\Pi]=-[\dot H,\Pi]$.
Since $\Pi^2=\Pi$, $\dot\Pi$ has only off-diagonal blocks
relative to $\Pi$ and $I-\Pi$. The same Sylvester estimate,
now between the two spectral subspaces of $H$, yields
\begin{equation}
 \norm{\dot\Pi}
 \leq\frac{\norm{(I-\Pi)\dot H\Pi}}{\Delta_0-2\norm V}
 \leq\frac{\norm{\dot V}}{\Delta_0-2\norm V}.
 \label{eq:projectorspeed}
\end{equation}
To retain the dependence on the coupling, use
$[\dot\Hp,P]=0$ to write
\[
 [\dot H,\Pi]=[\dot\Ho,\Pi]+[\dot\Hp,\Pi-P].
\]
For any Hermitian $Y$, $\norm{[Y,\Pi]}=\norm{(I-\Pi)Y\Pi}$.
Thus the first commutator on the right has norm at most
$\norm{\dot\Ho}$ and the second at most $2d\norm{\dot\Hp}$.
Combining this estimate with Eq.~\eqref{eq:projectorspeed}
and $d\leq\chi$ gives $\norm{\dot\Pi}\leq\Gamma$.
Substituting $d\leq \chi$ and $\norm{\dot\Pi}\leq \Gamma$ in
Eqs.~\eqref{eq:projectorleak} and~\eqref{eq:projectorprop}
proves Eqs.~\eqref{eq:leakbound} and~\eqref{eq:errorbound}.
Neither minimum is differentiated.

\section{Finite-size estimates for Rydberg arrays}
\label{app:pulse}

We give a choice of $c$ in $\omega_0=cn$ that guarantees
Eq.~\eqref{eq:target} for all $n$. Let $A$ be the peak
single-atom drive strength defined in Sec.~\ref{sec:graph}
and denote the total variation of $(\Delta(t),\Omega(t))$ by
\[
 B=\int_0^T\dd u\,
 \sqrt{\dot\Omega^2(u)+\dot\Delta^2(u)}.
\]
For a graph with at least one edge and $c>A$,
$g(t)\geq\omega_0-2\norm{V(t)}\geq n(c-A)$.
Following the same argument as for
Eqs.~\eqref{eq:full} and~\eqref{eq:rydbergcoupling},
we obtain
\begin{align*}
 \norm{\dot\Hp(t)}
 &\leq\frac n2\sqrt{\dot\Omega^2(t)+\dot\Delta^2(t)},\\
 \norm{\dot\Ho(t)}
 &\leq\sqrt{\frac n2}\,|\dot\Omega(t)|.
\end{align*}
Using the first entries of the minima in
Eqs.~\eqref{eq:mixing} and~\eqref{eq:rate} gives
$\chi(t)\leq A/[\sqrt{2n}(c-A)]$ and
\[
 \int_0^T \Gamma(u)\,\dd u\leq\frac{1}{\sqrt{2n}}
 \left[\frac{B}{c-A}+\frac{AB}{(c-A)^2}\right].
\]
Equations~\eqref{eq:errorbound} and~\eqref{eq:leakbound}
therefore give
\begin{align}
 \max_t\errU(t)
 &\leq\frac{1}{\sqrt{2n}}
 \left[\frac{2A+B}{c-A}
 +\frac{AB}{(c-A)^2}\right]\nonumber\\
 &\quad+\frac{1}{2(c-A)}
 \int_0^T\dd u\,\Omega^2(u),
 \label{eq:fullpulse}\\
 \max_t\sqrt{\pleak(t)}
 &\leq\frac{1}{\sqrt{2n}}
 \left[\frac{2A+B}{c-A}
 +\frac{AB}{(c-A)^2}\right],
 \label{eq:fullpulseleak}
\end{align}
where both maxima are taken over $0\leq t\leq T$.

For $A>0$, taking $c\geq2A$ ensures $A/(c-A)\leq1$.
Using $n\geq1$ in Eq.~\eqref{eq:fullpulse}, we find that
it suffices to choose
\begin{equation}
 c=A+\max\left\{
 A,\frac{\sqrt2(A+B)+A^2T/2}{\eta}
 \right\}.
 \label{eq:cchoice}
\end{equation}
Since $\pleak(t)\leq\errU^2(t)$ and $0<\eta<1$,
this choice guarantees Eq.~\eqref{eq:target}.
If $A=0$, both errors vanish identically.

For differentiable $\Delta(t)$ and $\Omega(t)$, substituting
Eq.~\eqref{eq:full} into Eq.~\eqref{eq:priorMLp} gives
\[
 \max_{0\leq t\leq T}\sqrt{\pleak(t)}
 \leq\frac{2A}{c}+\frac{B}{c-A}.
\]
An earlier estimate specific to IS leakage gives a
sufficient blockade strength of order $n^2$~\cite{ZhaoMEIP}.

\bibliographystyle{apsrev4-2}
\bibliography{ref}
\end{document}